\documentclass[sigconf,nonacm]{acmart}
\renewcommand\footnotetextcopyrightpermission[1]{}
\usepackage{array}
\usepackage{booktabs}
\usepackage{siunitx}
\begin{document}

\title{What It Costs to Remember: The Energy of Cached Context in LLM Agents}

\author{Mekhala Hithyshini Sreenivasa}
\affiliation{%
  \institution{Independent researcher}
  \country{USA}}
\thanks{The author is employed by Amazon. This is independent work, carried out by the author with the author's own
  resources, and it does not necessarily represent the views of Amazon.}

\begin{abstract}
An AI coding agent works in steps: each step sends the model the agent's whole history so far and asks for
the next action. That history is long and mostly unchanged from one step to the next, so serving systems
keep it in a cache instead of reading it again. Published estimates of agents' energy use assume that reusing
cached history costs 10\% of reading it fresh, a ratio taken from API prices. The direct energy measurements
that we found stop at histories of 8k tokens, while a typical agent step carries about 126k, so to our
knowledge the assumption has not been tested at the lengths agents use.

We measured the energy of cached history on 2$\times$ NVIDIA H100 GPUs serving the Qwen3-30B-A3B model with
vLLM, using calls shaped like real agent steps and cached histories of 16k to 240k tokens. In our setup, reading
the cached history cost only 0--3\% of reading it fresh. Writing the reply cost more as the history grew,
however, because each new token is computed against the whole history. Counting both, each 1,000 tokens of
cached history added a nearly constant 6\,J to every call. As a share of a fresh read, this cost fell as the
history grew, and it matched the 10\% assumption only near 128k tokens, close to the history of a typical agent
step. Sharing the GPUs among several sessions and storing the cache in 8-bit floating point (FP8) each lowered
the cost. We conclude that footprint models should charge cached history per token, mostly to output, rather
than as a fixed share of input.
\end{abstract}

\maketitle

\section{Introduction}

\begin{figure}[t]
  \centering
  \includegraphics[width=\columnwidth]{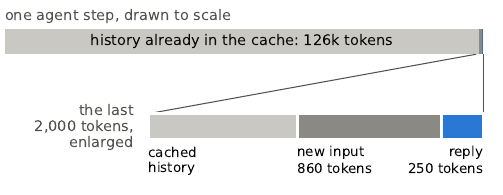}
  \caption{One step of a coding agent, drawn to scale from the median token counts in published
  traces~\cite{zhu2026tracelab}: 126k tokens of history already in the cache, about 860 tokens of new input and a
  reply of about 250 tokens. The lower bar enlarges the last 2,000 tokens. Each count is a median over steps, so
  the bar shows a typical step, not one recorded step. Almost all of a step is history that the model has read before.}
  \label{fig:step}
\end{figure}

\begin{figure}[t]
  \centering
  \includegraphics[width=\columnwidth]{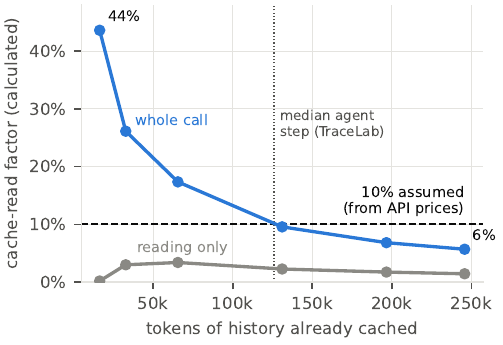}
  \caption{The energy that cached history adds to a call, as a share of reading the same history fresh (the
  cache-read factor $f(C)$ defined in Section~\ref{sec:method}, calculated from measured energy), against the 10\%
  assumed in footprint estimates. Reading the cached history costs 0--3\% (``reading only''). The whole call
  costs 44\% at 16k tokens and 6\% at 240k, and crosses 10\% near 128k, close to the median agent step (dotted line).}
  \label{fig:factor}
\end{figure}

An AI coding agent completes a task in a \emph{session} made of many \emph{steps}. In each step the agent sends
a large language model (LLM) its full history so far (instructions, files it has read, tool output and its own
earlier replies), and the model replies with the next action. The history grows by a little each step, so most
of it repeats. Traces of 4,300 sessions of two commercial coding agents show a median of about 126k tokens of
repeated history per step (90th percentile 467k), to which a step adds about 860 new tokens; replies have a
median of about 250 tokens~\cite{zhu2026tracelab} (Figure~\ref{fig:step}). A token is the unit of text a model
reads or writes, roughly three quarters of a word.

Serving systems avoid re-reading the repeated history with \emph{prefix caching}. While reading a prompt, the
model computes intermediate values for every token, called the key--value (KV) state; a prefix cache keeps this
state in GPU memory and reuses it when the next request starts with the same text~\cite{kwon2023vllm}. In the
traces above, about 96\% of input tokens were served this way~\cite{zhu2026tracelab}.

Estimates of agents' energy use therefore depend on what a cached token costs. Hausfather's widely read estimate,
based on his own Claude Code logs, assumes that a cached token costs 10\% of the energy of a freshly read input
token, with 1\% and 25\% as bounds~\cite{hausfather2026agentic}. The 10\% comes from the ratio of cache-read to
input prices in commercial APIs, not from a measurement. Prices are a commercial choice: open-model providers
charge 20--50\% of the input price for cache hits~\cite{fu2026cacheeng}. Direct energy measurements of cache hits,
meanwhile, stop at histories of 4k~\cite{ma2026irminsul} and 8k~\cite{shewale2026prefixbench} tokens, far below
the 126k of a typical agent step. Two recent energy models charge cached history to the writing of the reply, when
the model re-reads the cached KV state for every new token~\cite{cavagna2026simple,vartziotis2026rereading}, but
neither measured that cost at long history: one fitted its coefficients to prompts of at most 4k tokens, and the other
states that it has not been validated on long cached contexts. To our knowledge, the 10\% assumption has therefore
not been tested against measurement at the lengths agents use.

\paragraph{This work.} We measured the energy of agent-shaped calls with cached histories of 16k to 240k tokens on
datacenter GPUs. This paper makes three contributions:
\begin{enumerate}
  \item \emph{A measurement at agent lengths.} A controlled measurement, on 2$\times$ H100 GPUs, of the energy of
        calls that reuse 16k to 240k tokens of cached history, split into reading the prompt and writing the reply.
  \item \emph{A test of the 10\% assumption.} A direct comparison of that assumption with measured energy at each
        history length, and a cost per cached token that can replace it in footprint models.
  \item \emph{Two ways to lower the cost.} Measurements of two choices a provider can make at long history: serving
        several sessions on the same GPUs at once, and storing the cache in a smaller number format.
\end{enumerate}

\paragraph{Summary of findings.} In our setup, reading a cached history cost 0--3\% of reading it fresh. The whole
call still cost more as the history grew, because the reply is written against that history: each 1,000 cached
tokens added about 6\,J to every call, most of it while writing the reply. As a share of a fresh read, this is 44\%
at 16k tokens, 10\% at 128k and 6\% at 240k, so the 10\% assumption matched our measurements only near the history
of a typical agent step (Figure~\ref{fig:factor}). Over one cached session that grew to 261k tokens, writing
replies used about 80\% of the GPU energy. Sharing the GPUs saved 45\% per call with sixteen sessions at 64k tokens
and 20\% with four sessions at 240k, and storing the cache in 8-bit floating point (FP8) saved 17--20\% at 64k--240k.
A repeat of the main run on a second machine of the same type matched within 1--3\%.

\section{Background and Related Work}
\label{sec:background}

An LLM call has two phases. In \emph{prefill}, the model reads the whole prompt at once; in \emph{decode}, it
writes the reply one token at a time. Each decoded token is computed against the KV state of every token before it,
so a longer history makes every reply token more expensive even when the history itself is cached. A call whose
history is not in the cache is a \emph{miss}; one that reuses it is a \emph{hit}.

Prior measurements cover hits only at short history. Irminsul measured prefill energy at 4k tokens and found that an
exact prefix hit saved 86\% for a model with grouped-query attention and almost nothing for hybrid models that mix
attention with state-space layers~\cite{ma2026irminsul}. PrefixBench-H100 reported 20--24\% lower energy per request
with an 8k shared prefix on one H100~\cite{shewale2026prefixbench}.

The closest work at long history is Librarian, which fitted per-token energy coefficients for uncached input, cached
input and output to traces of coding agents on A100 and B200 GPUs, with inputs reaching more than 96k tokens~\cite{cho2026librarian}.
Its coefficients put a cached token at about 4.5--8\% of an uncached one; this ratio is our arithmetic on their published
numbers. Their model is linear in token counts, so it assumes that an output token costs the same at any history length.
Krupp et al.\ measured that it does not: on H100 and H200 GPUs, with histories up to 200k tokens, decode energy per
output token grew linearly with history~\cite{krupp2026realcost}. They switched prefix caching off, so their results
say nothing about cached history. Other studies of energy versus prompt length stay mostly below 16k
tokens~\cite{ma2026powercapping,vellaisamy2026tokenenergy,niu2025tokenpowerbench,caravaca2025prompts}, and an energy
model for agents leaves cache reuse to future work~\cite{fortuna2026agentslive}.

These two lines of work lead to different expectations for cached history. If a cached token costs a fixed share of a
fresh one, as footprint estimates assume~\cite{hausfather2026agentic}, then cached history adds 10\% of a fresh read at
every length. If instead the cost comes mainly from decode, as the measurements of Krupp et al.\ suggest for uncached
history~\cite{krupp2026realcost}, then each cached token adds a roughly fixed amount of energy to a call, and that amount
need not be a fixed share of a fresh read.

Three recent studies support the second expectation, but only one of them measures energy. Cavagna
et al.\ fitted an energy law to measurements on H100 GPUs with prompts of up to 4k tokens. Applying it to the statistics
of agent traces, they estimated that caching removes 93\% of the prefill energy, yet a cached agent call still costs
4.8 times as much as a non-agent one, because the whole history is re-read at every decode step~\cite{cavagna2026simple}.
Vartziotis et al.\ built an estimator that charges cached tokens only for these re-reads; on ten weeks of one
engineer's Claude Code traces it gave 25 times the energy of an estimator based on output tokens, and the authors note
that it has not been validated on long cached contexts~\cite{vartziotis2026rereading}. Wu et al.\ measured the energy of
every call in locally served multi-agent systems, mainly with a 9B model, and fitted a model with a separate term for
re-reading the KV state; unlike the other costs, that term did not shrink as the batch grew~\cite{wu2026prefilldecode}.
None of the three compares the cost of cached history with the 10\% assumption, and no study we found measures that cost
at the history lengths agents use. Section~\ref{sec:results} tests which of the two expectations our measurements follow.

\section{Method}
\label{sec:method}

\paragraph{Hardware and model.} We rented two NVIDIA H100 SXM 80GB GPUs and served Qwen3-30B-A3B-Instruct-2507 with
vLLM~0.32~\cite{kwon2023vllm}, with prefix caching on and the KV state stored in 16-bit format (bf16). We chose this
model for three reasons: it supports histories up to 262k tokens, longer than the 126k median agent step; it is a
mixture-of-experts model (about 3B of its 30B parameters are used per token), a design common in current deployed
models~\cite{qwen3}; and it is the model used in the ML.ENERGY benchmark runs~\cite{chung2025mlenergy}, which lets
others compare. We split the model across both GPUs (tensor parallelism) because one GPU cannot hold the 61\,GB of
weights together with the KV state of a 240k-token history.

\paragraph{Energy.} We read each GPU's cumulative energy counter through NVIDIA's management library (NVML), which
updates every \SI{0.1}{\second}, and summed both GPUs. We subtracted the idle power measured at the start of each run
(``active'' energy), because the question is what a call adds. All figures are GPU energy only: they exclude the CPU,
memory, network and building.

\paragraph{Calls.} We shaped calls on the agent traces above~\cite{zhu2026tracelab}. Each \emph{hit} adds about 1.3k
new tokens to the cached history (1k tokens of tool output plus the previous 256-token reply) and writes a reply of
exactly 256 tokens. We fixed the reply length, rather than letting the model stop, so that every condition does the
same decode work, and chose 256 because it is close to the trace median. Prompts are synthetic text with the same token
counts as the traces, because energy depends on the number of tokens, not their content, and synthetic text lets the
cached and uncached conditions see identical prompts.

\begin{table}[t]
  \caption{The four tests. Every call writes a reply of exactly 256 tokens. $C$ is the number of history tokens already
  in the cache, and $N$ the number of sessions served at once.}
  \label{tab:tests}
  \small
  \begin{tabular}{@{}p{0.19\columnwidth}>{\raggedright\arraybackslash}p{0.57\columnwidth}r@{}}
    \toprule
    Test & What varies & Repeats \\
    \midrule
    Cached call  & $C$ = 0, 4k, 16k, 32k, 64k, 128k, 192k, 240k tokens; one miss, then 8 hits & 3 \\
    Fresh prompt & prompts of 1k, 4k, 16k, 32k, 64k, 128k, 192k, 254k tokens; no cache & 3 \\
    Session      & one growing session: with and without the cache to 65k tokens (one GPU), with the cache to 261k & 1 \\
    Sharing      & $N$ = 4, 8, 16; $C$ = 0, 16k, 64k, 128k, 192k, 240k tokens & 2 \\
    \bottomrule
  \end{tabular}
\end{table}

\paragraph{Tests.} We ran four tests built from these calls (Table~\ref{tab:tests}). The main one is the
\emph{cached-call} test. At each history size $C$ it sends one \emph{miss}, which reads $C$ tokens fresh, followed by 8
hits on top of it. A miss starts with a unique tag, so that no earlier cache can be reused. We measured the 8 hits as one continuous
energy window, because a single hit can take less time than one counter update, and report energy per hit as the
window's energy divided by 8. We report medians over the repeats. The \emph{fresh-prompt} test reads prompts with no
cache, to measure reading and writing costs by length. The \emph{session} test runs one agent session, a 16k-token
system block followed by steps of 1k tokens of tool output and a 256-token reply, with and without cache reuse, to
measure a whole session rather than single calls. The \emph{sharing} test serves several sessions at once, as a
provider would, and divides each window's energy by its number of calls.

\paragraph{Cache-read factor.} To compare with the 10\% assumption, we define the cache-read factor
\[
  f(C) = \frac{E_\text{hit}(C) - E_\text{hit}(0)}{E_\text{prefill}(C)},
\]
where $E_\text{hit}(C)$ is the measured energy of a hit with $C$ cached tokens and $E_\text{prefill}(C)$ is the measured
energy of reading those $C$ tokens fresh. The numerator is the extra energy that the cached history adds to a call;
$f$ expresses it as a share of reading that history fresh, which is how the 10\% assumption is stated. We also report
$f$ using the hit's prefill energy alone.

\paragraph{Checks.} The server reported a cached-token count for every call, and it matched the count implied by our
design on all 377 calls. All 368 hits started much sooner than a fresh read of the same length would, which confirms
they used the cache. The GPUs never throttled: the clock stayed at 1980\,MHz and temperatures at 35--61\,\textdegree C.
Repeated hit windows differed by 4--8\%.

\section{Results}
\label{sec:results}

The results answer three questions, in the order of our contributions: what a call with cached history costs, and how
that cost splits between reading and writing (Section~\ref{sec:cost}); whether 10\% of a fresh read describes that cost
(Section~\ref{sec:ten}); and how much sharing the GPUs and a smaller number format lower it (Section~\ref{sec:lower}).
Section~\ref{sec:repeat} then repeats the main run on a second machine.

\subsection{What does a cached call cost?}
\label{sec:cost}

\begin{table}[t]
  \caption{Measured energy per call (active, J) and the calculated cache-read factor $f(C)$, 2$\times$ H100,
  bf16 KV cache, medians of three repeats. ``Fresh read'' is the prefill of a miss.}
  \label{tab:append}
  \small
  \begin{tabular}{@{}rrrrrr@{}}
    \toprule
    $C$ & fresh read & miss call & hit call & $f(C)$ & $f$, prefill only \\
    \midrule
    16k  & 246    & 699    & 506   & 0.44 & 0.00 \\
    32k  & 787    & 1,284  & 604   & 0.26 & 0.03 \\
    64k  & 2,398  & 3,034  & 815   & 0.17 & 0.03 \\
    128k & 8,099  & 9,015  & 1,173 & 0.10 & 0.02 \\
    192k & 17,075 & 18,269 & 1,564 & 0.07 & 0.02 \\
    240k & 26,023 & 27,486 & 1,879 & 0.06 & 0.01 \\
    \bottomrule
  \end{tabular}
\end{table}

\paragraph{The cache removes most of a call's energy.} In our setup, a call with 128k tokens of history used 1,173\,J
with the cache and 9,015\,J without it, 87\% less; at 240k tokens the saving was 93\% (Table~\ref{tab:append}). Over a
whole session, measured on a single GPU up to 65k tokens, reusing the cache cut GPU energy by 63\% (21.5 against
58.4\,kJ).

\paragraph{Reading cached history is nearly free, but writing over it is not.} The prefill of a hit cost only 0--3\% of
a fresh read of the same history (last column of Table~\ref{tab:append}). The whole hit, however, still cost more as
the history grew, from 506\,J at 16k to 1,879\,J at 240k. The difference is in decode. In our fresh-prompt sweep, the
energy of writing one token rose from 2.5\,J with 16k tokens of history to 7.6\,J with 254k (raw energy, including
idle), in line with Krupp et al.~\cite{krupp2026realcost}.

\begin{figure}[t]
  \centering
  \includegraphics[width=\columnwidth]{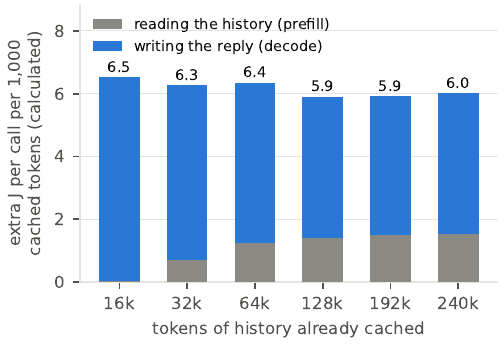}
  \caption{Extra energy per call per 1,000 cached tokens, calculated as $(E_\text{hit}(C) - E_\text{hit}(0))/C$ from
  measured hits and split by phase. It stays near 6\,J from 16k to 240k tokens, and most of it is spent writing the reply.}
  \label{fig:split}
\end{figure}

\paragraph{Cached history costs about 6\,J per 1,000 tokens per call.} Dividing the extra energy of a hit by the size of
its history gives a cost per cached token. In our setup it stayed between 5.9 and 6.5\,J per 1,000 tokens across 16k to
240k tokens (Figure~\ref{fig:split}). About 1.5\,J of it was prefill, and the remaining 4.5\,J came from writing the
256-token reply. Divided by the reply length, that is about \SI{18}{\milli\joule} per output token for every 1,000 tokens of
history; this figure is calculated, and it assumes the decode cost scales with reply length, which we have not yet tested.
A roughly fixed energy per cached token on every call is the second expectation of Section~\ref{sec:background}.

\paragraph{Writing replies dominates a long cached session.} One cached session that grew to 261k tokens over 188 steps used
227\,kJ (63\,Wh) of active GPU energy, measured as one continuous window. Summed over its calls, decode accounted for about
80\% of the session's energy (raw energy per call, including idle).

\subsection{Does the 10\% assumption describe that cost?}
\label{sec:ten}

\paragraph{The 10\% assumption holds only near 128k tokens.} The cache-read factor fell from 0.44 at 16k tokens to 0.10 at
128k and 0.06 at 240k (Figure~\ref{fig:factor}), so cached history did not cost a fixed share of a fresh read, which was
the first expectation of Section~\ref{sec:background}. This fall follows from the two costs growing at different rates, so
it is partly arithmetic: the cost of carrying a cached history grows in proportion to its length, while the cost of reading
it fresh grows faster, because each new token is read against all the earlier ones. A fit to 217 measured prefills puts the
energy of reading one more token at 10\,mJ at the start of a prompt, 26\,mJ at position 16k, 73\,mJ at 64k and 136\,mJ at
128k. The result still matters because footprint estimates are written as this ratio. Measured this way, 10\% is close
to right for the median agent step at 126k tokens, too low for shorter histories and too high for longer ones.

\subsection{How much can a provider lower the cost?}
\label{sec:lower}

\begin{figure}[t]
  \centering
  \includegraphics[width=\columnwidth]{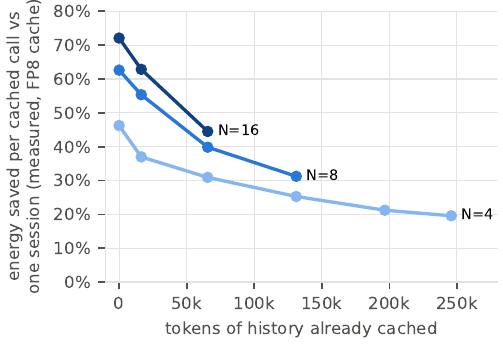}
  \caption{Energy saved per cached call when $N$ sessions share the GPUs, relative to one session at the same history, with
  an FP8 KV cache (measured). Each line ends where $N$ sessions no longer fit in GPU memory. The saving shrinks as the
  history grows: four sessions still save 20\% at 240k tokens.}
  \label{fig:sharing}
\end{figure}

\paragraph{Sharing the GPUs saves less as history grows.} A provider serves many sessions on the same GPUs at once, which
spreads the fixed cost of each step across them. We measured this in a follow-up run a week later, on a second pod of the
same type, with vLLM~0.33 and the KV cache stored in FP8 so that more sessions fit (about 1.79M tokens of room, against
896k in bf16). The saving per cached call shrank as the history grew (Figure~\ref{fig:sharing}). Sixteen sessions saved
72\% at the shortest history and 45\% at 64k, and did not fit beyond that; four sessions saved 46\% at the shortest history
and still 20\% at 240k. Every hit in every configuration was served from the cache, so sessions did not push each other's
history out. A likely reason the saving shrinks, which we did not test directly, is that sharing spreads only the costs that sessions have in common, such as reading the
model's weights, while each session still re-reads its own history at every step. This agrees with Wu et al., who found
that the energy of re-reading the KV state did not fall as the batch grew~\cite{wu2026prefilldecode}.

\begin{figure}[t]
  \centering
  \includegraphics[width=\columnwidth]{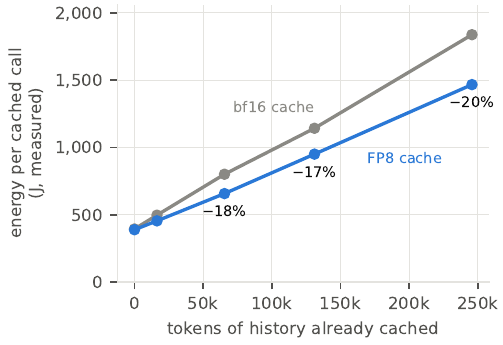}
  \caption{Energy per cached call with the KV cache stored in FP8 or bf16, one session, same pod and vLLM version (measured).
  FP8 lowers the energy of a cached call by 17--20\% from 64k tokens up.}
  \label{fig:fp8}
\end{figure}

\paragraph{Storing the cache in FP8 lowers the cost per cached token.} To separate the effect of FP8 from the change of
pod and vLLM version, we ran a bf16 baseline on the same pod. Against it, FP8 cut the energy of a cached call by 8\% at 16k
tokens and by 17--20\% at 64k--240k (Figure~\ref{fig:fp8}), lowering the cost of cached history from about 6 to about
4.4\,J per 1,000 tokens per call. We measured energy only; we did not test whether FP8 changes the model's answers.

\subsection{Does the main result repeat?}
\label{sec:repeat}

\paragraph{The results reproduce.} The same-pod bf16 baseline also repeats the main run on different hardware of the same type
and a newer vLLM. It matched within 1--3\%: a cached call at 128k used 1,143\,J against 1,173\,J, and the cache-read factor
was 0.093 against 0.096.

\section{Implications}

For footprint estimates, our measurements suggest modelling the energy of an agent step as
\[
  E_\text{step} \approx E_0 + e_\text{new}\, n_\text{new} + k \cdot C,
\]
where $n_\text{new}$ is the number of new input tokens, $C$ the cached history, and $k$ the cost per cached token: about
6\,J per 1,000 tokens in our setup with 256-token replies, and 4.4 with an FP8 cache. Because most of $k$ is spent writing,
it should be scaled by the number of output tokens rather than charged to input. Estimates that charge cached tokens a fixed
share of fresh input, as current ones do~\cite{hausfather2026agentic}, put this cost in the wrong place, and their error
changes sign with history length.

Water use follows energy. We did not measure it, but with the US factors of Li et al.~\cite{li2023thirsty} (4.2\,L per kWh,
counting both cooling water and the water used to generate the electricity; the cooling factors are averages that Microsoft
reported for its own data centres), a cached call with
128k tokens of history corresponds to an estimated 1.4\,mL of water against 10.6\,mL without the cache, and the 261k-token
session to about 270\,mL. About 87\% of this estimate is water used by power plants rather than by the data centre.

\section{Limitations}

Our measurements cover one model, one GPU type and one serving system. Models with other attention designs may behave
differently; Irminsul found almost no caching saving for hybrid models~\cite{ma2026irminsul}. Replies were fixed at 256 tokens,
so $k$ needs to be measured at other reply lengths before it is used for them. We report GPU energy only. Prompts are synthetic,
with token counts matched to real traces. Apart from the sharing test, we sent one request at a time; real services batch more
heavily, so our per-call figures are upper bounds. Each agent session ran once. The prefill-only figures for hits come from calls
of 0.1--0.9\,s, measured with a counter that updates every 0.1\,s, and are the least precise numbers in this paper.

\section{Conclusion}

Prefix caching removes most of the energy of an agent's long history, but not all of it, and the part that remains is not where
footprint estimates put it. On our H100 setup, reading a cached history cost 0--3\% of reading it fresh, yet the history still
added about 6\,J per 1,000 tokens to every call, most of it spent writing the reply. The 10\% rule of thumb matched our
measurements only near 128k tokens, close to the history of a typical agent step today. Our scripts and measurements are
available at \url{https://github.com/MEKHALA/cached-context-energy}.

\begin{acks}
The author used an AI assistant (Claude) to help write the experiment and analysis code and to draft this manuscript, and checked
all results. GPU time was rented from RunPod with the author's own funds.
\end{acks}

\bibliographystyle{ACM-Reference-Format}
\bibliography{refs}

\end{document}